\documentclass[twoside]{mhd}
\usepackage{graphicx}
\usepackage{bm}
\mhdhead{40}{1}{1}

\title{\uppercase{THE SYNCHRONIZED SOLAR DYNAMO}}

\author{F.~Stefani\inst{1*}, G.M. Horstmann\inst{1}, G. Mamatsashvili\inst{1,2}, T. Weier\inst{1}}

\institute{Helmholtz-Zentrum Dresden-Rossendorf, Bautzner Landstr. 400, 
01328 Dresden, Germany
\and
Abastumani Astrophysical Observatory, Abastumani 0301, Georgia}

\dedication{*Corresponding author: f.stefani@hzdr.de}

\begin{document}
\maketitle

\noindent
\textbf{Abstract:}
We present a model of the solar dynamo which appears capable of consistently explaining its various periodicities across a wide range of timescales. This model is based on the tidal triggering of three magneto-Rossby waves in the solar tachocline with periods ranging from 100 to 300 days. The first beat period of these three waves corresponds to the quasi-biennial oscillation (QBO) of 1.723 years, while the second beat period of 11.07\,years corresponds to the Schwabe cycle. A further beat between the 22.14-year Hale cycle and a 19.86-year period,  related to the rosette-like motion of the Sun around the barycenter of the planetary system, leads to a Suess-de Vries cycle of 193 years. 
A refined version of the model shows a strong correlation of up to 0.88 
with extreme solar events. The model may also explain why the Sun is much 
quieter than other stars of a similar type.


\section{Introduction}
\label{sec:intro}

Conventional modeling of solar magnetic activity relies on the $\alpha-\Omega$-dynamo concept, in which the $\Omega$-effect represents differential rotation at the solar tachocline, winding up a poloidal field into a toroidal field, while the $\alpha$-effect regenerates the poloidal field. By additionally incorporating the meridional circulation in the convection zone, modern dynamo models have become highly successful in explaining both the 11-year Schwabe cycle of sunspot numbers and their characteristic butterfly-like distribution \cite{Charbonneau2020}.

Although  the question of whether the Schwabe cycle is connected with the motion of the planets had been raised early on \cite{Wolf1859}, it was only recently that Hung \cite{Hung2007}, Scafetta \cite{Scafetta2012}, and Wilson \cite{Wilson2013} argued that the 11.07-year alignment period of the tidally dominant planets Venus, Earth, and Jupiter plays a key role in setting it. Our initial idea of how the tiny tidal forces exerted by those planets could have any influence on the solar dynamo was based on the numerical observation  that the current-driven Tayler instability tends to produce helicity oscillations without (or barely) changing its energy content \cite{Weber2015}. This makes the helicity, and the resulting $\alpha$-effect, susceptible to synchronization by even weak tidal forces. Indeed, a similar helicity synchronization effect was later observed in a Rayleigh-Bénard convection experiment involving torsional/sloshing motion \cite{Juestel2020,Juestel2022,Mitra2024}. 

Based on this idea, we employed a number of ODE as well as 1-D and 2-D PDE solar-dynamo models to demonstrate that the tidally synchronized part of the $\alpha$-effect can entrain a conventional $\alpha-\Omega$-dynamo to the Hale cycle of 22.14 years via parametric resonance \cite{Stefani2016,Stefani2019,Stefani2021,Klevs2023}. However, one problem with these models was that the basic 11.07-year periodicity was not evident in the tidal forces exerted by the aforementioned planets \cite{Nataf2022,Cionco2023}. In our recent work, we therefore took a step back and focused first on the two-planet spring tides, which occur every 118 days (Venus-Jupiter), 199 days (Earth-Jupiter) and 292 days (Venus-Earth). Remarkably, these periods correspond well to those of magneto-Rossby waves at the solar tachocline, which can therefore 
be resonantly excited with wave velocities of the order of m/s or more. 

This tidally-triggered wave excitation is central to our current solar dynamo synchronization model, which now seems capable of coherently explaining a variety of solar activity periods. In the next section, we will summarize that model, which had  been corroborated previously in \cite{Horstmann2023,Stefani2024,Stefani2025}. Then we will focus on the joint action of the three tidally-triggered waves, including its first beat period of 1.723\,years. This action will be shown to describe quite accurately the sequence of recent extreme solar events.

\section{Joint model of short-, medium- and long-term cycles}

The solar dynamo model to be used in the following is a simplified 1-D PDE  model incorporating the usual differential rotation at the tachocline, and a typical $\alpha$-term effect which is assumed to ``sit'' in the convection zone. Details of this model can be found in \cite{Stefani2025} and will not be reiterated here.
The first enhancement to the conventional model involves the addition of an extra $\alpha$-effect, which is assumed to result from the three tidally triggered magneto-Rossby waves. Their sum has the form
\begin{eqnarray}
s(t)&=& U \cos\left( 4\pi  \frac{t-t_{\rm VJ}}{  P_{\rm VJ}}\right) + V\cos\left( 4\pi  \frac{t-t_{\rm EJ}}{ P_{\rm EJ}} \right)+W\cos\left( 4\pi   \frac{t-t_{\rm VE}}{ P_{\rm VE}} \right) 
\end{eqnarray}
where we use the accurate two-planet synodic periods $P_{\rm VJ} = 0.64884$\,years, $P_{\rm EJ}=1.09207$\,years, $P_{\rm VE} = 1.59876$\,years, and the epochs of the corresponding conjunctions $t_{\rm VJ} = 2002.34$, $t_{\rm EJ} = 2003.09$, and $t_{\rm VE} = 2002.83$, all adopted from \cite{Scafetta2022}. For the moment, the pre-factors $U$, $V$, $W$ of the individual waves are set to 1 (this will be modified in the next section). The time-varying component of the 
$\alpha$-effect is thought to be a quadratic form of the three waves, with an additional resonance-like dependence on the toroidal field at the tachocline level
(see \cite{Horstmann2023,Stefani2024}).  Figure 1a shows the angle-averaged square of $s(t)$, one of the simplest embodiments of such a quadratic functional. 
What becomes evident here is the emergence of a first beat period of 1.723 years (629.29 days), alongside a second beat period of 11.07 years, as indicated by the green envelope. 

The second enhancement of the model involves a parametrized incorporation of the spin-orbit effect due to the rosette-like motion of the Sun, whose main period of 19.86\,years follows 
from the orbital motion of Jupiter and Saturn. Despite first attempts \cite{Shirley2023,Pierron2026}, the combined effect of the Sun's rotation 
around the 7$^{\circ}$-inclined axis and its complicated orbit around the barycenter of the planetary system is still not fully understood. Inspired by \cite{Abreu2012},  we incorporate this effect 
into a nonlinear term in the induction equation which governs the 
loss of toroidal field from the tachocline. As in \cite{Stefani2021,Stefani2024}, we assume this loss-term to be dependent on the Sun's orbital angular momentum $m(t)$ (normalized to its maximum) in the form 
$\kappa(t)=\kappa_0+\kappa_1 m(t)$. In the following we will use the parameter combination $\kappa_0=0.6$ and $\kappa_1=1.7$, which is slightly 
different from the values used in \cite{Stefani2024}. 

\begin{figure}[t]
  \centering
  \includegraphics[width=0.99\textwidth]{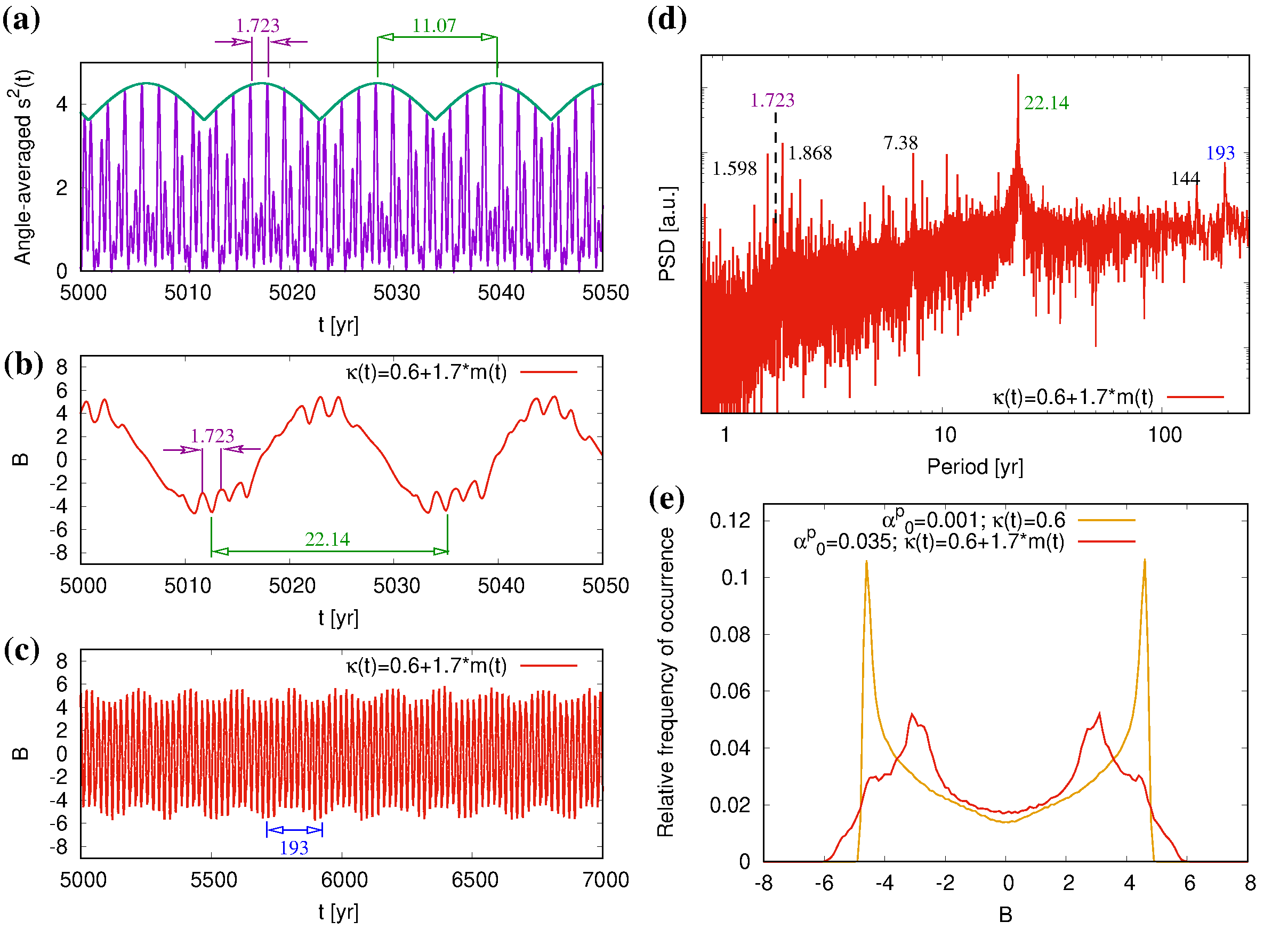}
  \caption{A representative dynamo simulation and its main results. (a) Angle-averaged squared sum of three equally-weighted waves with periods 118, 199, and 292\,days. (b) 50-year segment of the azimuthal field $B(t)$ for an amplitude $\alpha^p_0=0.035$ of the periodic $\alpha$-term, and a field-loss function $\kappa(t)=0.6+1.7 m(t)$, where $m(t)$ is the normalized orbital angular momentum of the Sun. (c) The same but for a 2000-year time segment. (d) Power spectral density of $B(t)$ from (c), with typical periods indicated. (e) Histograms of $B(t)$ for two models with different $\alpha^p_0$ and $\kappa(t)$, showing a significant flattening and an growing second peak at intermediate field strengths.}
  \label{fig:1}
\end{figure}

Figures 1b and 1c illustrate, for time intervals of different lengths, the resulting evolution of the toroidal magnetic field $B$ at the co-latitude of 72$^{\circ}$. Figure 1b clearly shows the superposition of the Hale cycle, which has already been synchronized to 22.14\,years, and an additional 1.723-year period, which we identify as the quasi-biennial oscillation (QBO). The much longer time interval in Figure 1c displays a clear 193-year signal which we identify as the Suess-de Vries cycle. 

The power spectrum of $B(t)$ is then shown in Figure 1d. Besides the dominant Hale and Suess-de Vries peaks it includes also a 1.723-year peak with its two side bands, a 7.38-year peak representing the third harmonic of the Hale cycle, and an interesting peak at 144\,years, which is three quarters of the Suess-de Vries period. As Figure 9 of \cite{Stefani2024} shows, the similarity between the long-period part of this spectrum and that of climate-related sediments from Lake Lisan \cite{Prasad2004} is truly remarkable.

Figure 1e shows the histogram of $B(t)$ both for the considered model (red) and a reference model (gold) containing a very small contribution of the periodic $\alpha$-term and constant $\kappa$. As can be seen here, there has been a significant shift in the histogram toward lower absolute values of $B$. This is due to the superposition of the 1.723-year QBO, which prevents the 22.14-year Hale cycle from remaining at its extreme values for too long. In
\cite{Stefani2025} we argued that this modification of the histogram could explain why the Sun's magnetic activity is significantly lower than that of other Sun-like stars, as has recently been demonstrated \cite{Reinhold2020}. At this point, one might even speculate about an ``anthropic principle'' in stellar dynamo physics. This would suggest that a synchronized and regularized dynamo, such as that of our Sun, could have been favorable for biological evolution by reducing the frequency and intensity of extreme solar events.

\section{A refined model for the occurrence of extreme solar events}

The following considerations focus on such extreme solar events. In a seminal paper, Velasco Herrera et al. \cite{Velasco2018}  analyzed the sequence of ground-level enhancement (GLE) events since the mid-1950s, finding evidence of an underlying phase-stable process with a dominant period of 1.73 years. It is highly surprising -- and difficult to explain by
internal dynamics -- that such a phase stability is observed over approximately six solar cycles. In our more recent work \cite{Stefani2026a,Stefani2026b}, partly including S-flare events, we constrained this period to 1.716-1.746\,years which is indeed very close to the 
theoretically predicted QBO period of 1.723 years.

\begin{figure}[h]
  \centering
  \includegraphics[width=0.99\textwidth]{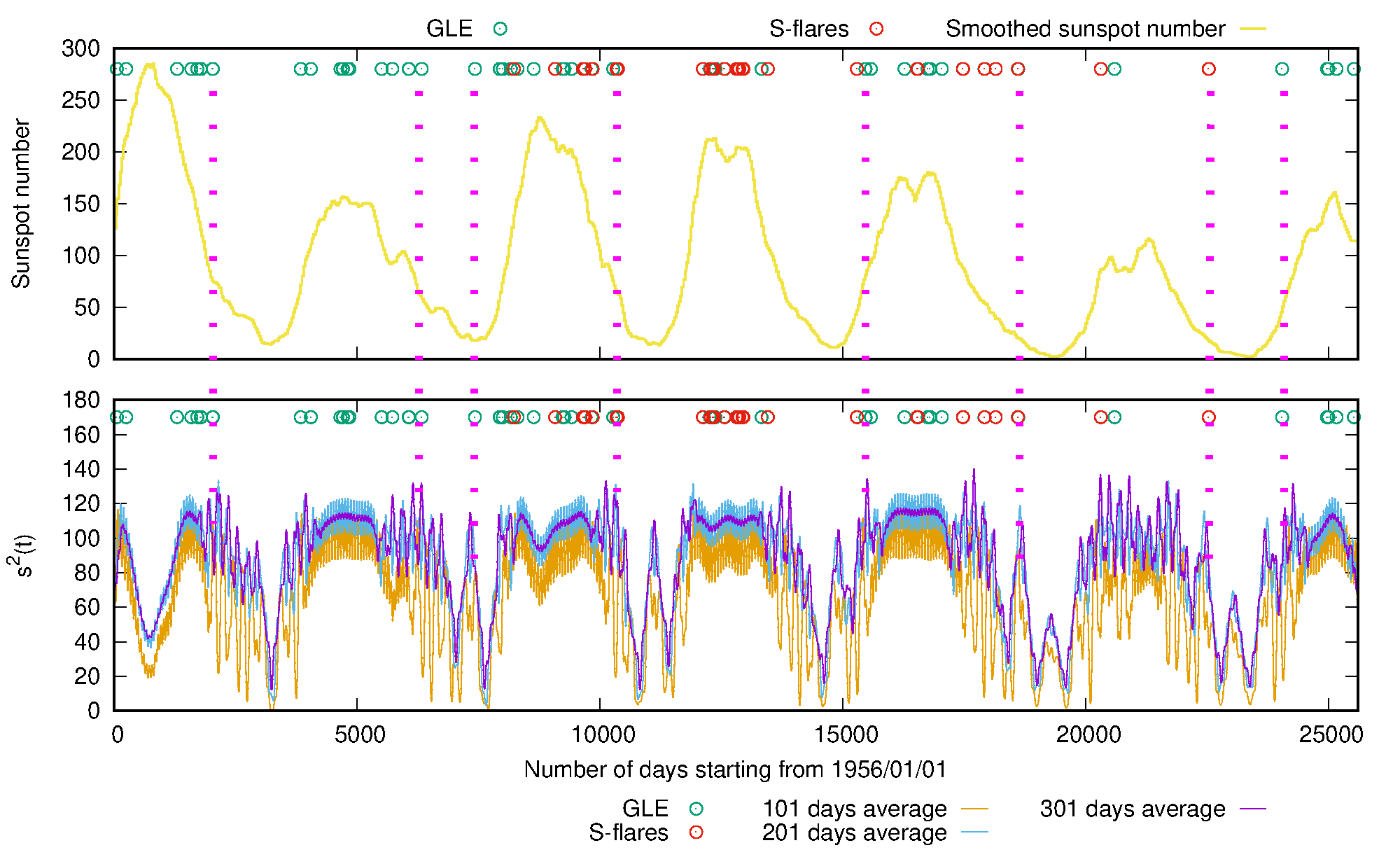}
  \caption{Extreme solar events since 1956, including 72 ground-level enhancement (GLE) events (green open circles) and 37 S-flare events (red open circles), alongside the 13-months-smoothed monthly sunspot numbers (top) and three (time-averaged) functions $s^2(t)$ resulting from the magneto-Rossby-wave theory with optimized pre-factors (bottom). The eight dotted vertical lines indicate some typical solar events for which the sunspot number was relatively low but 
  $s^2(t)$ was high.}
  \label{fig:2}
\end{figure}

Figure 2 illustrates some new aspects of this analysis. The upper panel shows the 72 GLE and 37 S-flare events from 1956 onwards, alongside the 13-month smoothed monthly total sunspot number (obtained from WDC-SILSO, Royal Observatory of Belgium, Brussels, https://www.sidc.be/SILSO/datafiles). When defining the correlation between the set of $N=109$ extreme solar events and any function $f(t)$ as
\begin{eqnarray}
{\rm Corr}&=&\frac{ \sum_{i=1}^{N} [f(t_i)-\overline{f(t)}]   }
{\sqrt{\sum_{i=1}^{N}  [f(t_i)-\overline{f(t)}]^2}} \; ,
\end{eqnarray}
we obtain a value of $\rm Corr=0.56$ when using this variant of the sunspot number (SSN) 
for $f(t)$. This relatively high correlation is not surprising, given that extreme solar events typically require a sufficiently strong magnetic field. However, some of these events (marked by the dotted vertical lines) occur at times when the sunspot number is comparatively low. Can this be explained by the magneto-Rossby wave theory?

While in the previous section we had exclusively used quadratic forms of $s(t)$ with constant values of $U$, $V$, and $W$, in the following we consider these pre-factors to depend on the toroidal magnetic field $B$. Indeed, as shown in \cite{Horstmann2023,Stefani2024}, the response of the magneto-Rossby waves to tidal triggers increases steeply with the prevailing toroidal field, but may also decrease to zero if this field becomes too large. 

We first estimate the magnetic field $B$ at the tachocline to depend on the 
averaged sunspot number $\rm SSN$ via $B=5.0 ({\rm SSN}/141.7)^{0.5}$\,T. Then we 
use the following positive-definite quartic ansatz for $U(B)$ 
(and equivalently for $V(B)$ and $W(B)$):
\begin{eqnarray}
U(B_{\varphi})&=&0.5 [u_0+ u_2 B^2 (1-B^2/B_u^2)]  
\{1+{\rm{sgn}}[u_0+ u_2 B^2 (1-B^2/B_u^2)]\}\;. 
\end{eqnarray}
Now we try to maximize the correlation of the extreme solar events with 
$s^2(t)$ by optimizing the defining parameters of the field-dependent 
pre-factors $U(B)$, $V(B)$ and $W(B)$.  In doing so, we 
also consider various time averages of the resulting 
$s^2(t)$ over $\rm NA$\,days, choosing in all cases the 
optimal time shift of $s^2(t)$
with respect to the time series of extreme events. 
For $\rm NA=101$\,days, $\rm NA=201$\,days, and 
$\rm NA=301$\,days the optimized parameters and the resulting 
correlations are shown in Table 1.
The corresponding curves $s^2(t)$ are shown in the bottom panel of Figure 2.

\begin{table}[]
\scriptsize
\caption{Optimized parameters of $s^2(t)$, according to the ansatz of Equation (3), 
and resulting correlations $\rm Corr$  between $s^2(t)$
and the 109 extreme solar 
events (GLEs and S-flares) for three time-averages 
over $\rm NA$\,days. The maximum correlation 
values in the  last column occur at the optimal time-shift of $\rm NS$\,days between 
the function $s^2(t)$ and the solar events that is indicated in the second-to-last column.
Here, a positive value means that the highest correlation
occurs for $s^2(t)$ taken at later times than the 
solar events themselves.}
\begin{tabular}{|c|ccc|ccc|ccc|c|c|}
\hline
$\rm {NA}$ (days) & $u_0$& $v_0$& $w_0$& $u_2$&$v_2$&$w_2$& $B_u$& $B_v$ &$B_w$&$\rm {NS}$ (days) & $\rm Corr$ \\
\hline
101&0&5.0&2.0&1.0&2.2&1.4&7.6&2.0&4.0&+75&0.722\\
201&0&6.5&2.0&1.0&2.2&1.8&7.8&2.0&4.5&+9&0.841\\
301&0&6.5&2.5&1.0&2.2&1.8&7.8&2.0&4.5&-24&0.878\\
\hline
\end{tabular}
\end{table}

The correlations of these functions with the extreme solar events, 
i.e. 0.722 for $\rm NA=101$\,days, 0.841 for $\rm NA=201$\,days, and 0.878 for $\rm NA=301$\,days, 
are significantly higher than the value 0.56 obtained for the smoothed monthly 
sunspot numbers. This enhancement of the correlation is partly due to the fact that 
some of the extreme solar events, which could hardly be understood from the 
sunspot number alone, are much better represented by the function $s^2(t)$ with 
optimized pre-factors. Eight of those events are indicated by the dotted vertical lines
in Figure 2.

In Table 2 and Figure 3 we show the corresponding results when 
using a combination of the 72 GLE events with an extended data set of
252 flares of X2-class or stronger.

\begin{table}[]
\scriptsize
\caption{Same as Table 1, but for 324 extreme solar events 
(GLE and flares of X2-class or stronger).}
\begin{tabular}{|c|ccc|ccc|ccc|c|c|}
\hline
$\rm {NA}$ (days) & $u_0$& $v_0$& $w_0$& $u_2$&$v_2$&$w_2$& $B_u$& $B_v$ &$B_w$&$\rm {NS}$ (days) & $\rm Corr$ \\
\hline
101&0&5.0&3.0&1.0&2.0&1.2&7.8&2.0&4.0&+84&0.762\\
201&0&5.5&2.0&1.0&1.6&1.8&7.8&2.0&4.5&+27&0.828\\
301&0&6.5&2.0&1.0&2.0&1.8&7.8&2.0&4.5&-18&0.873\\
\hline

\hline
\end{tabular}
\end{table}

\begin{figure}[t]
  \centering
  \includegraphics[width=0.99\textwidth]{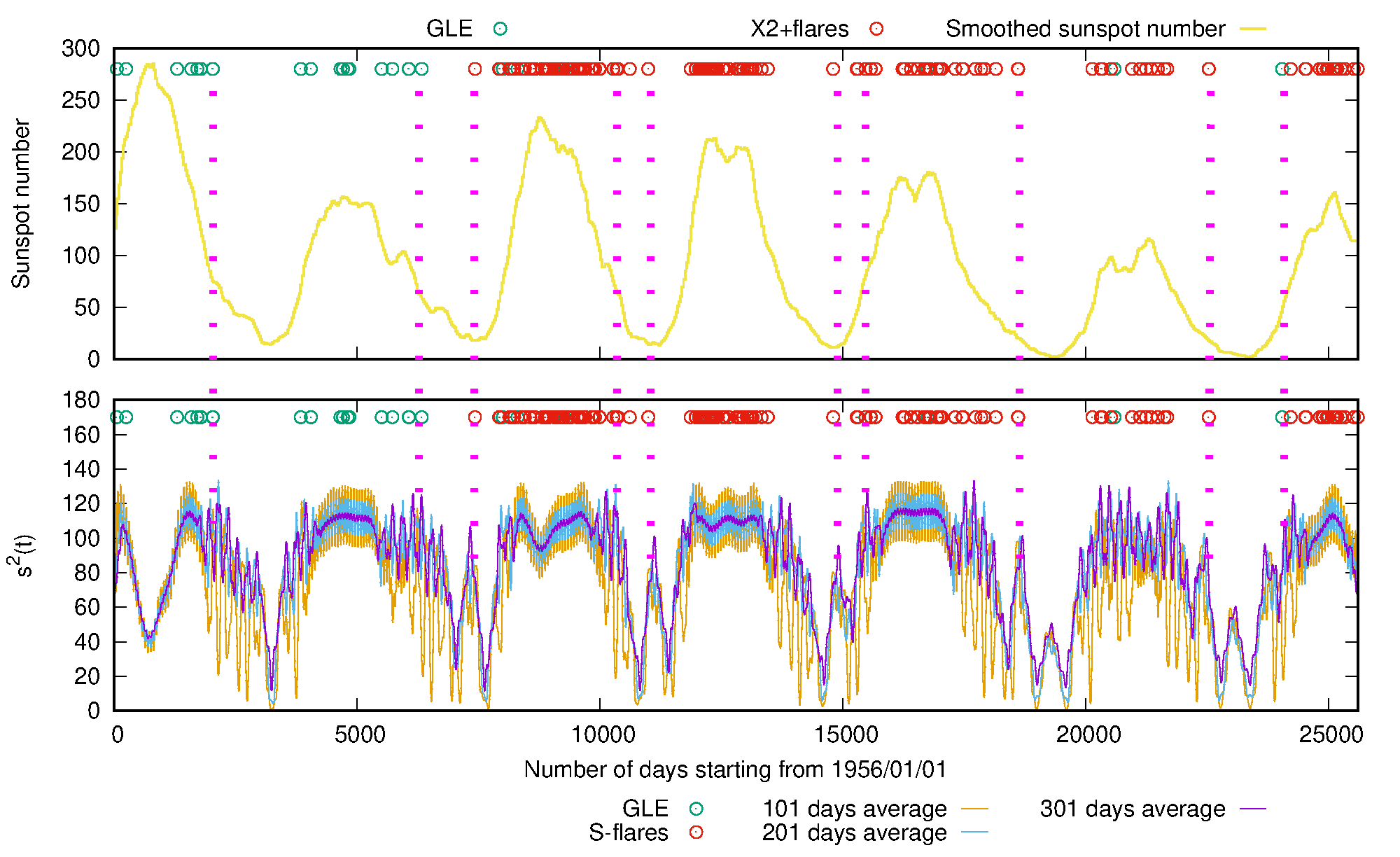}
  \caption{Extreme solar events since 1956, including 72 ground level enhancement (GLE) events (green open circles) and 252 X2+ flare events (red open circles), alongside the 13-month-smoothed monthly sunspot numbers (top) and the (time-averaged) function $s^2(t)$ resulting from the magneto-Rossby-wave theory with optimized pre-factors (bottom). The dotted vertical
  lines indicate some typical solar events for which the sunspot number was relatively low but the wave intensity was high.}
  \label{fig:3}
\end{figure}

The resulting correlations of $s^2(t)$ with this extended set of extreme solar 
events, i.e. 0.762 for $\rm NA=101$\,days, 0.828 for $\rm NA=201$\,days, and 0.873 for $\rm NA=301$\,days, 
are again substantially higher than the value of 0.64 obtained for the 
smoothed monthly sunspot numbers. For the best case, with a time average
$\rm NA=301$\,days, we illustrate the resulting $B$-dependencies of $U(B)$, $V(B)$, $W(B)$ 
in Figure 4. It is interesting to compare these curves with Figures
2, 3, and 4 of \cite{Stefani2024}, in which the $B$-dependencies of the three 
magneto-Rossby waves were mathematically derived (including the effect of a 
poorly constrained damping factor). For the 118\,days period (Venus-Jupiter),
the wave amplitude was shown to vanish for $B=0$, in agreement with the 
behavior seen now in Figure 4. By contrast, for the 292\,day period (Venus-Earth) the 
amplitude was already finite for $B=0$ but vanished somewhere close to $B=4$\,T, 
which is in excellent agreement with the inferred behavior of $W(B)$.
By contrast, the curve $V(B)$ in Figure 4 already terminates at even lower
values of $B$, which is somewhat at odds with the computed behavior 
in Figure 3 of \cite{Stefani2024}.

\begin{figure}[t]
  \centering
  \includegraphics[width=0.8\textwidth]{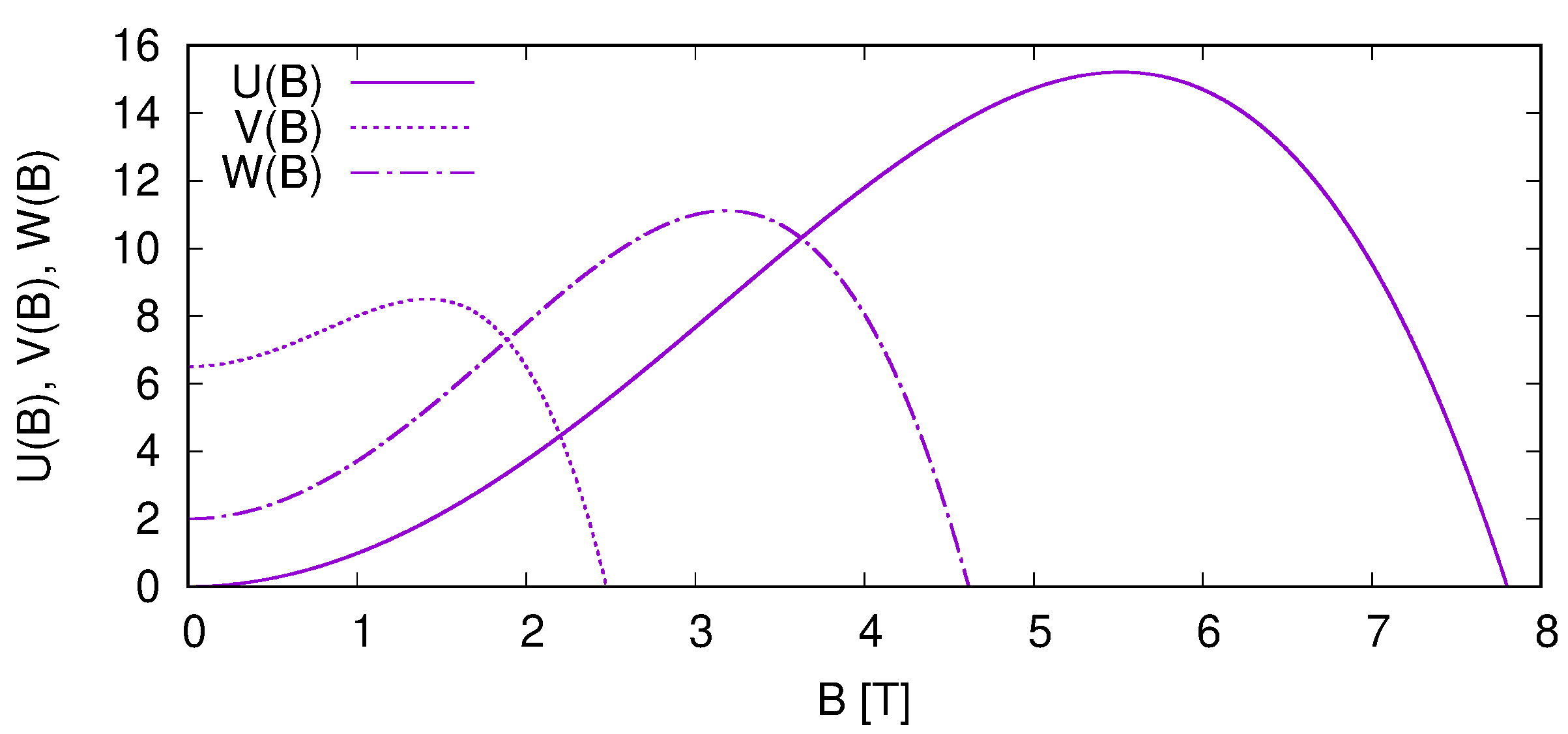}
  \caption{Dependence of the pre-factors $U$, $V$, $W$ of the three waves in 
  Equation (1) on the magnetic field $B$ at the tachocline, resulting from
  the optimization for $\rm NA=301$ (corresponding to the violet curve 
  in Figure 3).}
  \label{fig:4}
\end{figure}

\section{Conclusions}
In this paper, we have demonstrated that magneto-Rossby waves, triggered by three two-planet spring tides, can account for both the 22.14-year Hale cycle and the 1.723-year QBO of solar activity. With an optimized magnetic-field dependence, the theory shows a correlation with extreme solar events of up to 0.88. First attempts to apply this model to explain the Carrington event of 1859, and to predict future space weather, can be found in \cite{Stefani2026a}. Combined with the 
(yet poorly understood) spin-orbit coupling related to the 19.86-year barycentric motion, a 193-year Suess-de Vries cycle can also be obtained.
Notably, the model is remarkably self-consistent. Firstly, the 1.723-year QBO and the 11.07-year Schwabe cycle emerge as two distinct beat periods from the same combination of three magneto-Rossby waves.  Secondly, the 193-year Suess-de Vries cycle would not emerge as a beat period if the underlying 22.14-year Hale cycle were not phase-stable. 
Therefore, while many aspects of the model could certainly be improved, it would be quite surprising if it turned out to be fundamentally wrong.

\section*{Acknowledgments}
We would like to thank J. Beer (Zurich),  L. Jouve (Toulouse), M. Klevs (Riga), R. Stepanov (Perm) and N. Weber (Dresden) for their earlier contributions to the problem of solar dynamo synchronization.





\lastpageno	


\end{document}